\documentclass[sigconf,nonacm]{acmart}

\usepackage{booktabs}
\usepackage{multirow}
\usepackage{array}
\usepackage{needspace}
\newcolumntype{L}[1]{>{\raggedright\arraybackslash}p{#1}}

\setcopyright{none}

\begin{document}

\title{Where the Tokens Go: Decision Models and Harness Optimizations in a Production Coding Agent}

\author{Hakan Torun}
\affiliation{%
  \institution{XON}
  \country{T\"urkiye}}

\author{Ali Y{\i}lmaz}
\affiliation{%
  \institution{XON}
  \country{T\"urkiye}}

\renewcommand{\shortauthors}{Torun and Y{\i}lmaz}

\begin{abstract}
Coding agents are billed per token, and most of those tokens are chosen not by the model but by the
\emph{harness} around it. Yet little is documented about what a cost problem looks like from inside a
shipping agent. We measure what the harness does to cost in puq code, our production terminal coding
agent developed by XON. The measurements cover 504 test-graded multi-turn benchmark sessions,
single-turn task runs and same-model comparisons with five other agents. A harness has two kinds of
lever. \emph{Optimizations} are fixed rules, such as cache layout and digests of tool output.
\emph{Decisions} are made by a small \emph{decision model}: which tools, search results, effort and
model to use. Each call's prompt grows by the previous call's output, thinking included, and by
0.39--0.49 tokens per character of tool output. Four classes of harness defects silently re-billed
context already paid for, and two numbers in every usage report expose them. With model, effort, task
prompts and tests fixed, optimizations cut the cost of a twelve-turn session by 51\% on Claude Opus~5.5
and 28\% on Sonnet~5.5. Decisions saved the most: dropping effort from \texttt{high} to \texttt{medium}
cut cost by 17--40\%. With its model router choosing Sonnet, puq code finished a new real-world
benchmark for 65\% less than Claude Code on Opus, with every test passing. All decisions together cost
under 0.1\% of a session. On the same models, puq code cost about as much as Claude Code at equal
settings, or slightly less. In short sessions it cost less than Claude Code with a developer's everyday
profile, and in small samples less than three vendor CLIs. Levers must be measured on whole sessions:
gains of 40--61\% on single-turn tasks fell to within noise in sessions, and several levers that saved
tokens per call raised cost.
\end{abstract}


\maketitle

\section{Introduction}

A coding agent works in a loop. The model reads a prompt and calls a tool, the result is appended to the
conversation, and the next call sends the whole conversation again. Models are stateless, so each call
pays again, at least at the cache-read rate, for everything before it. In our twelve-turn benchmark
sessions, puq code makes 49--72 model calls and reads 3.6--7.4 million cached tokens per session. Almost
none of those tokens are typed by the user. They are tool definitions, system prompt, file contents, test
logs and the model's own earlier thinking, and the harness, the program around the model that builds each prompt and runs its tools, decides what goes in.

That the harness matters for accuracy is well established~\cite{yang2024sweagent,merrill2026terminalbench},
and recent work shows it matters for cost~\cite{sayedali2026harness,liu2026solpi,vats2026scaffold,xiao2026agentdiet,lindenbauer2025complexity}.
Less is documented about what a cost problem looks like from inside a shipping agent. In this experience report, we document it for puq code, the terminal coding agent we develop at puq.ai~\cite{puq2026code}, which serves models
from several providers through puq.ai's gateway. puq code is a fork of oh-my-pi (OMP)~\cite{omp2026}, an open-source coding agent that builds on the Pi agent toolkit~\cite{pi2026}.

A harness can act on cost through two kinds of lever. \emph{Optimizations} are fixed rules: keep the prompt prefix
byte-stable so it stays cached, digest a test log into a short summary before it enters the context, batch an edit with its
check. \emph{Decisions} need judgment about the request or the code: which tools a session will need,
which file answers a question phrased in the user's words, whether a turn needs
\texttt{high} effort, which model a session needs. A rule costs nothing, but it cannot read a request. The main model, the one that does the coding work, can read it, but only at its own price and inside its own context. puq code hands these decisions to a small
\emph{decision model} that answers multiple-choice questions with a probability for each option. Every
cost-relevant change reported here was measured on multi-turn sessions before it shipped, and changes
that measured worse were reverted. We ask five questions:

\begin{description}
\item[RQ1] Where do the tokens of a multi-turn agent session go, and how does the prompt grow from call to call?
\item[RQ2] Which harness defects inflate cost without changing the result, and how can they be detected?
\item[RQ3] With model, effort, task prompts and tests fixed, how much can harness optimizations alone reduce cost?
\item[RQ4] Which decisions should the harness make for the user, how can a small decision model make them, and what do they save and cost?
\item[RQ5] How does puq code's cost compare with other agents on the same models?
\end{description}

\needspace{4\baselineskip}
\paragraph{Contributions.}
\begin{enumerate}
\item A map of the cost levers of a coding-agent harness, each marked as a rule or a decision, with its
measured effect, including the levers we turned off (Section~\ref{sec:levers}).
\item A cost anatomy of multi-turn sessions, and an accounting model of prompt growth calibrated on the
previous call's output and on tool results (Section~\ref{sec:anatomy}).
\item A taxonomy of four cache-defect classes with measured before/after costs, and a per-turn diagnostic
for them, tested retroactively on 239 stored sessions (Section~\ref{sec:defects}).
\item An optimization-only cost reduction of 51\% (Opus) and 28\% (Sonnet) on a twelve-turn session with
the same tests passing, broken down by change (Section~\ref{sec:gains}).
\item A design for decision models in an agent loop, and what each decision saves and costs (Section~\ref{sec:decisions}). A lower effort level saves 17--40\%, and routing the session to Sonnet~5.5 saves 65\% against Claude Code on Opus~5.5 with every test passing. Search ranked by the decision model finds code that word-overlap ranking misses. Together, the decisions cost under 0.1\% of session cost.
\item A same-model comparison against five other agents (Claude Code, Codex CLI, Muse Code, Antigravity
and OpenCode) on eight models, with 95\% intervals where the samples allow (Section~\ref{sec:vendor}).
\item Negative results: levers that reduced tokens per call but raised cost, and single-turn gains that
vanished in sessions (Section~\ref{sec:negative}).
\end{enumerate}

\section{Background: What a Call Costs}
\label{sec:background}

Anthropic's prompt cache is a prefix match~\cite{anthropic2026caching}. A request that shares its first
$k$ tokens (its \emph{prefix}) with a recent request reads those tokens from cache. On Opus~5.5 and Sonnet~5.5 a cache read
costs a twentieth of fresh input (input neither read from nor written to the cache)~\cite{anthropic2026pricing,anthropic2026notes}. Our price table keeps
Sonnet's earlier rate of a tenth (Table~\ref{tab:prices}). A cache write costs 1.25 times fresh input and
lives for five minutes, refreshed on every hit. The harness marks how far a request is to be cached with a \emph{cache breakpoint}. One changed byte near the front of the prompt, in its \emph{fixed prefix} of tool definitions and system prompt, turns the rest of the conversation into a write, which we call a \emph{rewrite}. On Opus~5.5 that write
costs 25 times the read it replaced. A cache also belongs to one model: it holds the attention keys and
values that model computed for the prefix~\cite{lumer2026cache}, so switching models mid-session writes
the whole conversation again.

Two consequences shape everything below. First, whatever enters the context is paid for again, at the read price, on every later call until the session ends or the context is compacted, that is, shortened by the harness. Second, any harness behavior that perturbs the prefix turns a cheap read into an expensive write without changing the answer.

Reasoning effort is a request parameter that sets how much the model spends on a response, including its \emph{thinking}, the reasoning text it writes before it answers or calls a tool. On the Claude~5.x models studied here thinking is adaptive, and effort, not a token budget, sets
its depth~\cite{anthropic2026effort,anthropic2026thinking}. Haiku~4.5 still takes an explicit thinking
budget. Anthropic documents that changing the request's top-level effort
invalidates the cached conversation, while an effort change sent inside the messages, a beta feature on
the models that support it, leaves the cached prefix intact~\cite{anthropic2026caching,anthropic2026effort}.
Which form a harness sends therefore matters for cost (Section~\ref{sec:defects}). Thinking tokens are
billed as output. On the Claude~5.x models they are carried forward as context on later calls, while
Haiku~4.5 keeps them only for the turn in progress~\cite{anthropic2026thinking}.

\section{Context and Method}
\label{sec:method}

\paragraph{Terminology.} A \emph{call} is one request to the model. A \emph{turn} is one user message together with every call the agent makes to answer it, a \emph{session} is one conversation of one or more turns, and a \emph{resumed turn} is any turn after a session's first. In a comparison, a \emph{cell} is one combination of what is held fixed, usually a model, a scenario and an effort level. The agents or variants compared in a cell are its \emph{sides}, or its \emph{arms} when there are more than two, and a session count per cell is the count on each side. A \emph{state} is one of the successive builds of the harness in Table~\ref{tab:journey}.

\subsection{The agent}
The decision model is served by puq.ai,
and its cost is included in every puq code figure. Most of the tool, search and output decisions,
together with several rules, run in one built-in extension, the \emph{puq optimizer}, which can be switched
off as a whole. The puq optimizer should not be confused with the optimizations of Section~\ref{sec:gains}. Its own effect is reported in Section~\ref{sec:decide-search}. We describe changes at the level of the pattern. Prompts and the decision model's
criteria, the conditions under which it picks each option, are not disclosed.

\subsection{Scenarios}
\begin{itemize}
\item \emph{Short}: four dependent turns in a Go HTTP service (8 files, 667 lines). The agent fixes
three injected bugs, adds a language, enforces a length limit and collapses whitespace. Go tests run at
the end.
\item \emph{Eight-turn}: eight turns on the same Go service: discovery, a new language, a length limit
with an HTTP~400, whitespace collapsing, \texttt{go vet} and tests, an error-response refactor, a new test
file and a summary. Three added tests and the Go suite run at the end.
\item \emph{Long}: twelve dependent turns in a Python application of about 25,000 lines. The agent
explores the code, fixes three injected bugs described as user reports, builds four specified
features, runs tests, answers questions about the code, refactors, reviews the session's changes and
writes a changelog.
\item \emph{Hard}: ten dependent turns on the same Go service: exploration, the three injected bugs with
regression tests, a language, a length limit, whitespace collapsing, \texttt{Accept-Language}
negotiation, a single source of truth with a new endpoint, a handler refactor, a review of edge cases and
a summary.
\item \emph{Real world}: a small Python billing toolkit we built for this study (35 passing tests in 12
files) and two six-turn sessions phrased the way users and colleagues write. One brings six bug tickets:
floating-point money, pagination and CSV quoting, month-end renewals, a report window on daylight-saving
days, SQL and CSV injection, and a debug flag. The other brings six product tasks: a new rate-limiter
module, retries with backoff, command-line flags with documentation, removing a deprecated export,
splitting a module and renaming a function, and a test suite graded by mutation testing.
\end{itemize}

The long scenario is graded after every turn, in a snapshot, on four checks: that turn's tests, every earlier turn's tests (to catch regressions), the project's existing suite, and expected keywords in answers to the question turns.
The hard and real-world scenarios are also graded after every turn, on that turn's tests or expected
answers. The real-world one also reruns earlier turns' tests and the whole suite.
We validated every added test both ways: the starting code fails it and a reference solution passes
it.

Table~\ref{tab:data} lists the study's 504 multi-turn sessions (3,561 turns) by purpose, with the dates
they ran. The other tables and figures give only $n$. Pilot sessions serve at most as a check in
Section~\ref{sec:others}. A discarded run and the development sessions of the model router, an opt-in feature that chooses the model for a session (Section~\ref{sec:routing}), are not used. Twelve of the router's development sessions ran on a three-turn scenario not described here. Sections~\ref{sec:decisions}
and~\ref{sec:negative} also draw on single-turn task runs outside these totals. Each is one prompt in a fresh
session, to find code, read a long test log or make an edit. Most ran on Claude Haiku~4.5, and each task was run one to three times. For these runs we give dollar amounts only where they are priced with
Table~\ref{tab:prices}, and otherwise percentages between arms of the same run.

\begin{table}[t]
\caption{The 504 multi-turn sessions (3,561 turns) by purpose, with the dates they ran in 2026. Both
sides of every comparison are included, and a session can serve several uses. Single-turn task runs
(Sep~19--29) are outside these totals.}
\label{tab:data}
\small
\begin{tabular}{@{}L{3.35cm}lrl@{}}
\toprule
Purpose & Dates & $n$ & Sec. \\
\midrule
\emph{Harness optimizer} & Sep~21--Oct~8 & 308 & \\
\setlength{\leftskip}{0.8em}Harness states, ablations, lever tests & & & \ref{sec:anatomy}--\ref{sec:decisions}, \ref{sec:negative} \\
\setlength{\leftskip}{0.8em}Claude Code, everyday profile & Oct~1, 3 & & \ref{sec:profile} \\
\setlength{\leftskip}{0.8em}Claude Code, clean profile & Oct~7 & & \ref{sec:effort}, \ref{sec:equal} \\
\emph{Other agents} & Oct~15--20 & 92 & \\
\setlength{\leftskip}{0.8em}Reported & Oct~16, 20 & 42 & \ref{sec:others}--\ref{sec:opencode} \\
\setlength{\leftskip}{0.8em}Pilots and a discarded run, excluded & & 50 & \ref{sec:others}--\ref{sec:opencode} \\
\emph{Model router} & Oct~21--Nov~5 & 104 & \\
\setlength{\leftskip}{0.8em}Router comparisons & Oct~27, Nov~5 & 20 & \ref{sec:routing} \\
\setlength{\leftskip}{0.8em}Lever tests & Oct~21 & 18 & \ref{sec:negative} \\
\setlength{\leftskip}{0.8em}Router development, not reported & & 66 & --- \\
\midrule
Total & & 504 & \\
\bottomrule
\end{tabular}
\end{table}

\subsection{Protocol}

\emph{Same model} on both sides of a comparison. puq code runs Claude Sonnet~5.5, Opus~5.5 and Fable~5.1 against Anthropic's Claude Code. On the other providers it runs GPT-6 Sol against OpenAI's Codex CLI, Muse Spark~1.3 against Meta's Muse Code, Gemini~3.8 Flash against Google's Antigravity, and MiMo-V2.6-Pro and DeepSeek V4 Pro against OpenCode, a third-party agent. Only Section~\ref{sec:routing} lets puq code
choose its model.

\emph{Effort} is set by flag on both sides of these comparisons, at \texttt{high} or \texttt{medium}. DeepSeek V4 Pro runs at \texttt{high} because puq code offers no \texttt{medium} for it.
Section~\ref{sec:routing} and the default-settings comparison of Section~\ref{sec:effort} leave every agent
at its default effort.

\emph{Builds.} puq code changed during the study, so both sides of a comparison ran in the same
window (Table~\ref{tab:data}). Unless stated otherwise, puq code is the final state of
Table~\ref{tab:journey}, whose settings became the next release's defaults. The everyday-profile
comparison (Section~\ref{sec:profile}) ran an earlier build. The router and the
comparisons with other providers (Sections~\ref{sec:others}--\ref{sec:opencode}) ran later development
builds or releases, mostly from source.

\emph{Clean profiles.} Claude Code, Codex CLI, Muse Code and OpenCode run from an empty configuration
directory, with no user plugins, skills, MCP servers or settings. Antigravity needs its login under the
user's home, so it ran on the real profile, which held no context file or MCP server. Claude Code is also
run from one author's everyday profile as a separate condition, because that is
how many developers use it. With that profile, Claude Code's first request carried 35--37k tokens
(Table~\ref{tab:profile}). From a clean profile it carried 16.1k (Section~\ref{sec:anatomy}). The two are reported
separately.

\emph{Three sessions per cell} for most comparisons, because single sessions of one cell varied by
up to $\pm$40\% around its mean.

\subsection{Cost and integrity}
A session's dollar cost is its token counts multiplied by one price table (Table~\ref{tab:prices}). For Claude, the table holds Anthropic's list prices when the study began, with five-minute cache writes~\cite{anthropic2026pricing,anthropic2026notes},
so before/after comparisons are rate-identical. For the other models, it holds their providers' list
prices~\cite{openai2026pricing,google2026pricing,meta2026pricing,xiaomi2026pricing,deepseek2026pricing}.
Tokens are counted by kind: fresh input, cache
writes, cache reads and output. The table keeps Sonnet~5.5 cache reads at \$0.20 per million tokens, the
price when the study began. At the current \$0.10~\cite{anthropic2026notes} every Sonnet cost is lower and
its cache-read share smaller. For example, the Sonnet before/after reduction in Section~\ref{sec:gains}
stays at 28\%, and the Sonnet gap in Table~\ref{tab:profile} is $-49\%$ instead of $-52\%$. Both sides of
a comparison are priced with the same list prices. A routed session is priced call by call, at the model
that served each call. A path that reports no cache writes has all its uncached input priced as
fresh input. Because agents reach the same model through different billing channels, we compare tokens by
type as well as cost. From the clean-profile comparisons on, every session on Claude models is checked
for history rewrites and an uncached tail, the end of a request billed as fresh input, with the rules of Section~\ref{sec:defects}. Earlier puq code sessions are covered by the retroactive scan in that section. A session whose numbers break for a measurement reason
does not count. Rewrites that the harness makes by design, such as the one in Section~\ref{sec:effort}, stay
in the numbers.

\begin{table}[t]
\caption{List prices behind every dollar figure, in USD per million tokens, with cache writes at the
five-minute rate (GPT-6 Sol: 30 minutes; ---: none). Sonnet~5.5 cache reads are kept at \$0.20, the price
when the study began (now \$0.10). DeepSeek V4 Pro is at its off-peak rate, which applied when its
sessions ran. Gemini~3.8 Flash is at its rate through December~31, 2026, which doubles on January~1, 2027. Muse Spark~1.3 is at its Standard-mode rate.}
\label{tab:prices}
\small
\begin{tabular}{@{}lrrrr@{}}
\toprule
Model & Fresh input & Cache write & Cache read & Output \\
\midrule
Claude Opus 5.5 & 4.00 & 5.00 & 0.20 & 20.00 \\
Claude Sonnet 5.5 & 2.00 & 2.50 & 0.20 & 10.00 \\
Claude Fable 5.1 & 10.00 & 12.50 & 0.25 & 50.00 \\
Claude Opus 5 & 5.00 & 6.25 & 0.50 & 25.00 \\
Claude Haiku 4.5 & 1.00 & 1.25 & 0.10 & 5.00 \\
GPT-6 Sol & 2.00 & 2.50 & 0.20 & 10.00 \\
Muse Spark 1.3 & 1.25 & --- & 0.15 & 4.25 \\
Gemini 3.8 Flash & 0.75 & --- & 0.075 & 3.75 \\
MiMo-V2.6-Pro & 0.435 & --- & 0.0036 & 0.87 \\
DeepSeek V4 Pro & 0.66 & --- & 0.022 & 1.98 \\
\bottomrule
\end{tabular}
\end{table}

\paragraph{Uncertainty.} Most cells hold two or three sessions per side. For the main comparisons we give
95\% Welch intervals for the ratio of geometric means, computed on log cost per session. Point estimates
in text and tables are ratios of arithmetic means, computed before rounding. In the clean-profile comparison cells the median
coefficient of variation of session cost is 9\%, so with three sessions per side a difference must
exceed roughly 15--25\% before its interval excludes zero. We call a difference \emph{resolved} when its 95\% interval excludes zero, and \emph{within noise} when it is no larger than the spread between sessions of the same cell.

\section{Cost Levers of a Harness}
\label{sec:levers}

Table~\ref{tab:levers} lists the cost levers we built or tried, with who decides each one and what it
measured. The accounting of Section~\ref{sec:background} sets the targets: whatever enters the context is
paid for again on every later call, a changed prefix is paid for as a write, and every call re-reads
everything before it. That leaves four places to act: what enters the context, whether the cached prefix
survives, how many calls a turn takes, and what each call costs, through the effort level and the model.

Each lever is an optimization, a \emph{rule} applied the same way every time, or a \emph{decision}, made by the decision model. Rules suit what must not vary: a prefix stays cached only if it is
rebuilt byte for byte, and a test log can be digested without understanding the task. Decisions suit
what depends on the request: which tools, which lines, which effort, which model. The table also lists
what we measured and turned off: several decisions that looked like savings added calls or cache writes.

\begin{table*}[t]
\caption{Cost levers built or tried in puq code. Rule: applied the same way every time. Decision: made by
the decision model. Effects are from multi-turn sessions unless marked single-turn
(Section~\ref{sec:method}). Percentages are cost changes unless stated otherwise.}
\label{tab:levers}
\small
\begin{tabular}{@{}L{4.3cm}L{2.9cm}L{7.5cm}l@{}}
\toprule
Lever & Decided by & Measured effect & Sec. \\
\midrule
\multicolumn{4}{@{}l}{\emph{In the product}} \\
Stable prefix: tool list and system prompt pinned per session; top-level effort decided once and only raised; cache breakpoint on the newest message & Rule & Defects D1--D4 fixed, e.g.\ cache writes per 8-turn Opus~5 session 232k $\rightarrow$ 44k & \ref{sec:defects} \\
Test-run digest; 8k-character cap on kept output & Rule, no model call & Kept tool output, summed over a day of Opus sessions, 925k $\rightarrow$ 183k characters & \ref{sec:gains} \\
Fewer calls: whole reads up to 400 lines, seen lines kept across turns, batching, editable search results & Rule & Calls per 12-turn session 59--96 $\rightarrow$ 49--72 & \ref{sec:gains} \\
Tool set, skill list and repository map & Decision, once per session & First request 9.9k tokens, 12.4k with the puq optimizer off; single-turn: $+47\%$ without the tool-set decision, $+45\%$ without the map & \ref{sec:decide-search} \\
Code search: files and lines for a question & Decision per call; word overlap without it & Single-turn: $-18\%$ beyond the same tool ranked by word overlap; questions in the user's words: answer in the top three for 0 of 5 by word overlap, 4--5 of 5 by the decision model & \ref{sec:decide-search} \\
Long-output filter and grep digest & Rule for error lines, decision for the rest & Single-turn test-log task $-78\%$; in long sessions the filter fired 2--3 times and the digest cut grep output by 58\%, both within noise in cost & \ref{sec:decide-search} \\
Effort level & Decision, per session or per turn & \texttt{high} $\rightarrow$ \texttt{medium}: $-17$ to $-40\%$; original criteria, at default settings: $+10$ to $+54\%$ against Claude Code; recalibrated criteria: $-13\%$ and $-19\%$ & \ref{sec:effort} \\
Model & Decision, per session, one step up at most; opt-in & $-64\%$ against Opus~5.5 alone; $-65\%$ against Claude Code on Opus~5.5 & \ref{sec:routing} \\
\midrule
\multicolumn{4}{@{}l}{\emph{Measured and turned off}} \\
Prefetching likely code at the start of a turn & Decision per turn & Located lines: single-turn find tasks $-38$ to $-44\%$, sessions within noise; whole files: sessions $0$ to $+32\%$ & \ref{sec:negative} \\
Stepping simple prompts down to a cheaper model & Decision per prompt & Single-turn: $-30\%$ (interval spans zero), $+3.3$ calls per task & \ref{sec:negative} \\
Reshaping grep results & Decision per call & Grep output $-28\%$, more calls, cost $+17\%$ & \ref{sec:negative} \\
Handing discovery to a sub-agent & Decision, once per session & Never used by the model; 1.5k more tokens of prefix & \ref{sec:negative} \\
Re-picking effort every turn through the request's top-level value & Decision per turn & 50--109k tokens of history rewritten per change (Sonnet~5.5) & \ref{sec:negative} \\
\bottomrule
\end{tabular}
\end{table*}

\section{RQ1: Cost Composition and Prompt Growth}
\label{sec:anatomy}

RQ1 asks where the tokens of a multi-turn agent session go and how the prompt grows from call to call.

\begin{figure}[t]
\centering
\includegraphics[width=\columnwidth]{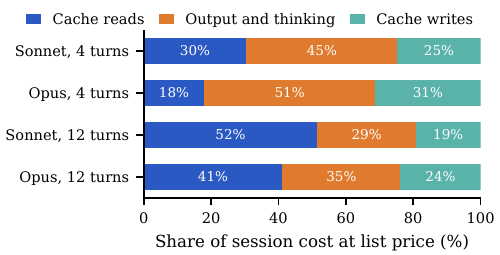}
\caption{What a puq code session pays for, by token type (effort \texttt{high}, $n=3$ per cell, prices of Table~\ref{tab:prices}).}
\label{fig:anatomy}
\end{figure}

\paragraph{Composition.} Figure~\ref{fig:anatomy} splits the cost of puq code's sessions by token type. In four-turn sessions
the largest share is output, thinking included: 45\% on Sonnet and 51\% on Opus. In twelve-turn sessions, by contrast,
the largest share is cache reads (52\% and 41\%), the price of carrying context forward call after call.

\paragraph{Prompt growth.} Within a turn, each call's prompt is the previous prompt plus what the previous
call added. A least-squares fit over all 777 within-turn call pairs of the eleven twelve-turn sessions in
the first two states of Table~\ref{tab:journey} (five on Opus, six on Sonnet; $R^2 = 0.998$) gives
\begin{equation}
\Delta\text{prompt} \approx 0.99\, o_{t-1} + (0.39\text{--}0.49)\, c_t + 46\, r_t,
\end{equation}
where $o_{t-1}$ is the previous call's output in tokens, $c_t$ the characters of new tool output and
$r_t$ the number of new tool results. The per-character coefficient is 0.39 for file reads, 0.44 for
grep and 0.49 for shell output. The six sessions of the final state give 0.99, 0.38--0.47 and 65
($R^2 = 0.994$). This is an accounting model rather than a law. The first coefficient says that the
previous output, thinking included, re-enters the prompt whole. The second is the tokenizer's rate for
each kind of output, and the third is the fixed framing around each tool result. Across a turn boundary the new user message
adds its own tokens. Two consequences follow. First, on these models, every token of thinking the model writes is replayed in full on later calls. Second, a 50,000-character test log becomes roughly 25,000 tokens that stay in the context until the session ends.
In a long session, then, the bill is set by the \emph{number of calls} and by \emph{how much output and tool
output each call carries}, more than by the system prompt.

\begin{figure}[t]
\centering
\includegraphics[width=\columnwidth]{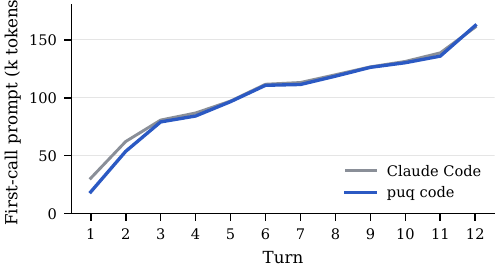}
\caption{First-call prompt size per turn in the twelve-turn scenario (Opus~5.5, mean of three sessions
per agent). The lean prefix is diluted by carried context within three turns.}
\label{fig:context}
\end{figure}

\paragraph{The fixed prefix fades.} puq code's first request is 10.1k tokens in the short scenario,
against 16.1k for Claude Code on a clean profile. In the long scenario the first requests are 18.7k
for puq code and 30.5k for Claude Code. Figure~\ref{fig:context} shows this gap shrinking: 39\% on turn~1, 2\% by turn~3, and gone by
turn~12. This suggests that a lean system prompt lowers the cost of short sessions but has little effect on the cost of long ones.

\section{RQ2: Defects That Re-Bill Paid Context}
\label{sec:defects}

RQ2 asks which harness defects inflate cost without changing the result and how they can be detected. We found four such classes of defect (Table~\ref{tab:defects}). None was visible
in single-turn benchmarks, and we noticed each one only through its cost.

\begin{table*}[t]
\caption{Cache-defect classes found in puq code, with measured cost before and after the fix (tokens, and
their cost at the prices of Table~\ref{tab:prices}).}
\label{tab:defects}
\small
\begin{tabular}{@{}L{3.1cm}L{7.6cm}L{5.6cm}@{}}
\toprule
Class & Mechanism & Before $\rightarrow$ after \\
\midrule
D1 Cache-key drift & Automatic effort re-picked every turn and sent as the request's top-level effort; each change invalidated the cached conversation & Cache writes per 8-turn Opus~5 session 232k $\rightarrow$ 44k (\$1.45 $\rightarrow$ \$0.28; effort resolved once per session) \\
D2 Prefix mutation by tools & A planning tool joined the tool list on turn~2; elsewhere an automatic tool-set expansion fired on an unrelated word mid-session & Turn-2 first-call writes on Opus~5.5 44--58k $\rightarrow$ 3.3k (\$0.22--0.29 $\rightarrow$ \$0.02) \\
D3 Self-editing system prompt & The agent kept the project's instruction file current; the file is part of the system prompt, so every resumed turn saw a changed block & Writes per resumed turn on Opus~5.5 110--200k $\rightarrow$ 2--33k (\$0.55--1.00 $\rightarrow$ \$0.01--0.17; system prompt pinned per session); 8--9 instruction-file edits per session $\rightarrow$ 0 \\
D4 Uncached tail & Annotations on stale tool results displaced the newest message's cache breakpoint, so the end of every request went out at full price & Fresh input per 12-turn session 31--59k $\rightarrow$ ${\sim}$0.2k (\$0.06--0.23 $\rightarrow$ $<$\$0.01) \\
\bottomrule
\end{tabular}
\end{table*}

\paragraph{Effort and the cache.} D1 appeared on Claude Opus~5, where puq code sent a re-picked effort as
the request's top-level value. Claude Haiku~4.5, which still takes an explicit thinking budget, shows the
analogous mechanism directly against the API. An 11,776-token prompt sent with a budget of 2048 wrote
11,776 tokens, and the same request then read all of them. A budget of 4096 wrote them again, and 2048 read them
again. On the current models the form of the request decides whether the cache survives, as documented
(Section~\ref{sec:background}). Sent inside the messages, effort changes left an Opus~5.5 session's cached
prefix intact through three changes, writing 0.4--3.2k tokens on each turn's first call. Sent as the top-level value, each change on Sonnet~5.5 rewrote 50--109k tokens of history
(Section~\ref{sec:negative}). We did not try the per-message form on Sonnet~5.5, where it is also
documented for adaptive thinking~\cite{anthropic2026effort}.

\begin{figure}[t]
\centering
\includegraphics[width=\columnwidth]{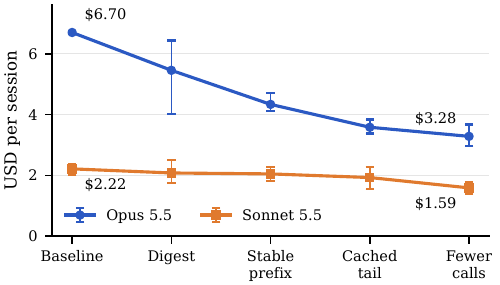}
\caption{Cost per twelve-turn puq code session in the harness states of Table~\ref{tab:journey} (same model, task
prompts and tests; effort \texttt{high}; prices of Table~\ref{tab:prices}). Markers show the mean,
whiskers the cheapest and the most expensive session.}
\label{fig:journey}
\end{figure}

\paragraph{Diagnostic.} Defects D1--D3 all show in one number: \emph{how much of the previous turn's final
prompt the first call of a turn reads from cache}. While the prefix holds and the context is not
compacted, that read covers the previous prompt almost entirely, so a shortfall means a rewrite (the \emph{shortfall rule}). D4 shows
up instead as fresh input. Both numbers are in every usage report and independent of the agent. A
simpler rule, that the first-call read never drops (the \emph{never-drop rule}), fires only when a rewrite follows an intact turn.
Under D2 the read stayed at the unchanged leading block. In one Opus session it went from 3,749 to 8,968
to 142,799 tokens over the first three turns, while turn~2 wrote 49,532.

We ran both rules over the 239
multi-turn puq code sessions stored from the harness-optimizer runs of Table~\ref{tab:data}, counting a
shortfall of more than 5k tokens and 10\% of the previous prompt. For D2, in the 31 twelve-turn sessions run before its fix, the shortfall rule flags a turn-2 rewrite in 29 and the never-drop rule in one. For D3, in the five Opus sessions that rewrote most resumed turns, the shortfall rule flags 8--9 turns each and the never-drop rule 1--2. For D1, in the session where it occurred, the shortfall rule flags 6 turns and the never-drop rule 3. The never-drop rule also raised eight alarms on turns that rewrote nothing. After all four fixes, in the 90 puq code sessions run alongside the clean-profile comparisons with Claude Code, the shortfall rule flags one turn, where the harness deliberately rewrote 22k tokens while the context was still small.

\section{RQ3: Savings from Optimizations Alone}
\label{sec:gains}

RQ3 asks how much harness optimizations alone can reduce cost. With model, effort (\texttt{high}), task prompts, tests and prices fixed, optimizations cut puq code's
twelve-turn session from \$6.70 to \$3.28 on Opus ($-51\%$, 95\% CI $-62\%$ to $-36\%$) and from \$2.22 to
\$1.59 on Sonnet ($-28\%$, $-44\%$ to $-8\%$). Every turn passed its tests in every state
(Figure~\ref{fig:journey}, Table~\ref{tab:journey}). Only the harness changes between states, its system
prompt included. It chooses neither effort nor model here, and its decision model picks tools and ranks
search results in every state, so the steps measure optimizations. Both end-to-end reductions are
resolved, but of the eight single steps only Opus's cached-tail step is ($-17\%$, $-29\%$ to $-3\%$), so
the attribution to single steps below is descriptive.

\begin{table}[t]
\caption{Harness states behind Figure~\ref{fig:journey}, cumulative, with cost per twelve-turn session
($n$ sessions). Each state is a local build measured before release. The final state's settings became
the next release's defaults.}
\label{tab:journey}
\small
\begin{tabular}{@{}L{1.45cm}L{3.45cm}rr@{}}
\toprule
State & Added & Opus & Sonnet \\
\midrule
Baseline & D1 fixed; keyword trigger of D2 and prompt pin of D3 & \$6.70 (2) & \$2.22 (3) \\
Digest & Test-run digest, 8k cap on kept output & \$5.45 (3) & \$2.08 (3) \\
Stable prefix & Stable tool list (D2), narrowed docs rule (D3), seen lines kept on resume, failures grouped & \$4.34 (3) & \$2.05 (3) \\
Cached tail & Uncached-tail fix (D4) and smaller fixes & \$3.58 (3) & \$1.93 (3) \\
Fewer calls & Whole reads $\leq$400 lines, editable search results, step batching & \$3.28 (3) & \$1.59 (3) \\
\bottomrule
\end{tabular}
\end{table}

\paragraph{Carried tool output.} The accounting model of Section~\ref{sec:anatomy} says that tool output costs in proportion to its length. Without a digest, a 1,402-line test run was kept at 1,355 lines. puq code replaces any
test run longer than 1,500 characters with a deterministic digest, with no model call. The digest keeps progress and summary lines, groups failures by error with one line each, and counts rather than repeats anything that an earlier run in the context already showed.
With an 8,000-character cap on any kept output, this cut kept tool output from 925k to 183k characters,
summed over a day of Opus sessions. Claude Code's model does the same on its own when it pipes test runs
through \texttt{tail} or \texttt{grep}. Per long Opus session, puq code with the grouped digest carried
36--77k characters of test output, against 25--41k for Claude Code.

\paragraph{What each step changed.} The cost changed per step as follows, Opus first and Sonnet second.
\emph{Digest} ($-19\%$, $-6\%$): carried test output fell, as above. \emph{Stable prefix} ($-21\%$, $-1\%$): Opus sessions lost 8--9 edits to instruction files (D3) and up
to ten log-recovery calls each, and their spread narrowed from \$2.40 to \$0.59. Sonnet sessions had
shown neither pattern. \emph{Cached tail} ($-17\%$, $-6\%$): the D4 fix removed 45--59k fresh input tokens per Opus
session, at most about \$0.23 of the \$0.75 step. \emph{Fewer calls} ($-8\%$, $-18\%$): calls fell from 59--96 to 49--72 per long session, and from
15--30 to 13--19 per short one (23--30 to 13--19 on Opus).

The stable-prefix and final states removed three sources of wasted calls.

\emph{Re-reads after summaries.} Every summarized read of a 100--400-line file was followed by a
ranged re-read of the same file, so such files are now read whole.

\emph{Edit-tool amnesia on resume.} Each resumed turn runs in a new process, and the edit tool forgot which
lines the model had seen, so 1--3 edits per short session were rejected and retried. Seen lines now
carry across turns.

\emph{One step at a time.} Edits, checks and lookups went out one per call. puq code now batches an
edit with its check, batches independent lookups, and lets a code-search result be edited without
re-reading the file. SoL-Pi's automated search retained the first of these, batching an edit with its check, under the name Action Fusion. Added to Pi on its own, it lowered token cost by 8\%~\cite{liu2026solpi}.

\section{RQ4: Decision Models}
\label{sec:decisions}

RQ4 asks which decisions the harness should make for the user, how a small decision model can make them, and what they save and cost. Some choices need judgment that no rule supplies. Examples are whether a session will need a planning tool, which file
answers ``stop a client from uploading an enormous JSON payload'' when the code only says
\texttt{MaxBytesReader}, and whether a turn needs \texttt{high} effort. Each depends on the request and the code.
The main model could make these decisions, but at its own price and inside its own context, where every added
token is re-read on later calls. puq code asks a small decision model instead.

\subsection{Decisions and design principles}
\label{sec:decide-how}

The decisions fall into three groups (Table~\ref{tab:levers}). \emph{Session decisions} are made on the first prompt: which tool groups the session starts with, whether the system prompt carries the skill list and a map of the repository, the effort level and, where the user enables it, the model. \emph{Per-call decisions} cover which files and lines a code search returns, which lines of a long output or grep the filter keeps beyond the error lines a rule picks, and whether an empty grep gets a search result attached. \emph{Sub-agent decisions} cover whether a delegated sub-task runs on a cheaper model or at a lower effort.
Four principles govern how the harness uses the answers.

\emph{Decide once what the prefix depends on.} Session decisions are stored with the session, so a
resumed process rebuilds the same bytes instead of asking again. Asking again is how D1 and D2 began
(Section~\ref{sec:defects}). Where a change rewrites the cached conversation, a later turn may widen a
session decision, by adding a tool group, raising the effort or moving up one model, but never narrow it.

\emph{Act on probabilities, with thresholds set by the cost of an error.} The decision model answers
multiple-choice questions with a probability for each option. A wrongly routed session runs on the wrong
model, while a missed route only leaves it on the default. The router therefore acts only on a confident pick
and offers ``none of these'' as an option of its own. A search result is attached to an empty grep only
when the decision model rates the answer as present.

\emph{Keep a path without the model.} Search falls back to ranking by word overlap, test digests
need no model call, and a failed effort decision falls back to a fixed level. A prompted chat model
does not stand in for the decision model on its own, because its one-label answers carry no calibrated
probabilities. If an answer is still pending after a short delay, the harness sends a second, identical request and uses whichever answer arrives first.

\emph{Count every decision in the session's cost.} The decision model is served by puq.ai, not by an outside provider, so we price its calls ourselves. Each decision call is recorded with the session's usage,
and every puq code figure in this paper includes it.

\paragraph{What the decisions cost.} In multi-turn sessions the decisions cost \$0.009 across the twelve
puq code sessions of Table~\ref{tab:tokens}, \$0.022 across 54 puq code sessions of the equal-settings
runs (Section~\ref{sec:equal}) and \$0.005 across the eight puq code sessions of the real-world scenario
(Section~\ref{sec:routing}). Each time this was under 0.1\% of session cost. Four long sessions called the
decision model 22 times in all. In single-turn tasks on Haiku~4.5 the share was larger, 15\% of the cost
of the decision-ranked arm below.

\subsection{Search, tools and output}
\label{sec:decide-search}

\paragraph{Single-turn tasks.} On six questions of the form ``where is \ldots'' in two repositories, on
Haiku~4.5 with one run per task, the model without a search tool took 36 calls (\$0.179 at the prices
of Table~\ref{tab:prices}). A search tool that scopes the repository and follows symbols from definition
to use, ranking by word overlap, took 20 calls (\$0.084). The same tool ranking with the decision model
took 15 (\$0.069), 18\% less again with the decision model's own cost included. Most of the gain came from the tool's design, and ranking with the decision model added the rest. With both, Haiku~4.5 needed fewer calls per question
(2.2--2.5) than Sonnet~5 without them (3.2). On ten tasks that find code, read a 1,547-line test log or
make an edit, switching off only the tool-set decision raised cost by 47\%, and only the repository map
by 45\% (two runs per task). In puq
code, the puq optimizer (Section~\ref{sec:method}) cut the cost of eleven such tasks by 40\%, 61\% and 47\% in
three measurements of the default configuration on Haiku~4.5, with the same accuracy.

\paragraph{Questions in the user's words.} A recall evaluation calls the search directly, without a model
loop, on 33 questions with known answers. Five of them are paraphrased in business terms that share no words with the code. On these, word-overlap ranking finds no answer at any depth, while the decision model places the
answer in its top three for all five (four of five in its first version). On questions that share words
with the code, word overlap did as well as that first version or better. These results suggest that the decision model helps where
the user's vocabulary and the code's differ.

\paragraph{Multi-turn sessions.} In sessions on Sonnet~5.5 and Opus~5.5, however, the puq optimizer mattered far less.
Switching it off in the same binary, with one session per cell, left a short Sonnet session, a short Opus
session and the first ten turns of a long Sonnet session within noise. With $n = 1$, this does not resolve its effect. The single-turn gains had come
mostly from the long-output filter ($-78\%$ on the test-log task) and the search tool ($-35\%$ on finding
code). In sessions the filter fired two or three times per long session. The grep digest cut grep
output from 83k to 35k characters over ten firings ($-58\%$), about 12k characters per long Sonnet
session. That is a few percent of session cost at most, within noise. What remains is a smaller prefix. The first request held 9.9k tokens with the puq optimizer and 12.4k without it. Claude Code's first request with the everyday profile, measured alongside, held 28.8k, after that profile was trimmed on October~5 (from 19 to 7
agents; 35--37k before, Table~\ref{tab:profile}). Most of that gap is the profile: from a clean profile,
Claude Code's first request carried 16.1k tokens. The rest is puq code's
smaller system prompt and tool set.
Our results suggest that per-call decisions save the most where the main model is weak or the task is short. For a strong model in a
long session, the decisions that changed cost were the ones
a model cannot make for itself: how much effort to spend, and which model to run.

\begin{table*}[t]
\caption{Letting puq code choose the model (Section~\ref{sec:routing}): mean per session, each agent at its
default effort, priced with Table~\ref{tab:prices} at the model that served each call. $\Delta$ is relative to
the first row of each block, with a 95\% Welch interval where the sample gives one. Hard: two sessions
per arm. Real world: two sessions of each six-turn type per arm. Passing: sessions in which every test
passed.}
\label{tab:routing}
\small
\begin{tabular}{@{}llrrrrrr@{}}
\toprule
Scenario & Arm & Passing & Calls & Output & Cache read & Cost (USD) & $\Delta$ [95\% CI] \\
\midrule
Hard, 10 turns & puq code, Opus 5.5 & 2/2 & 47.5 & 43.3k & 2.32M & 1.82 & \\
& puq code, Sonnet 5.5 & 2/2 & 30.5 & 29.3k & 1.00M & 0.65 & $-64\%$ \\
& puq code, routed (all Sonnet 5.5) & 2/2 & 30.0 & 28.1k & 1.00M & 0.65 & $-64\%$ \\
& puq code, Haiku 4.5 & 1/2 & 131.0 & 57.3k & 8.74M & 1.31 & $-28\%$ \\
\midrule
Real world, 6 turns & Claude Code, Opus 5.5 & 4/4 & 28.0 & 30.8k & 1.15M & 1.10 & \\
& puq code, Opus 5.5 & 4/4 & 32.8 & 28.6k & 1.20M & 1.09 & $-1\%$ [$-22$, $+23$] \\
& puq code, routed (all Sonnet 5.5) & 4/4 & 25.0 & 16.5k & 0.64M & 0.38 & $-65\%$ [$-71$, $-59$] \\
\bottomrule
\end{tabular}
\end{table*}

\subsection{Effort level}
\label{sec:effort}

\begin{figure}[t]
\centering
\includegraphics[width=\columnwidth]{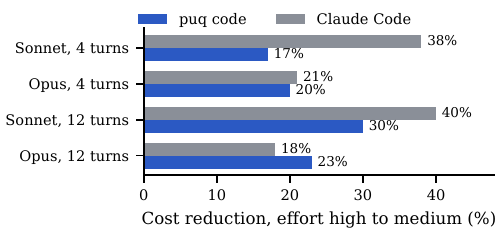}
\caption{Cost reduction from effort \texttt{high} to \texttt{medium}, each agent against itself ($n=3$, all
tests pass). puq code's \texttt{high} and \texttt{medium} sessions ran on two pre-release builds with the
same settings.}
\label{fig:effort}
\end{figure}

Dropping effort from \texttt{high} to \texttt{medium} cut every cell by 17--40\% for puq code and Claude
Code alike, and every test still passed (Figure~\ref{fig:effort}). At up to 40\%, that is about twice the
largest single step in Table~\ref{tab:journey} (21\%).

Without an effort flag, the decision model picks the effort, so its criteria decide how much of this
saving a user gets. Against Claude Code, with three sessions per cell, puq code cost 10--54\% more at each agent's defaults, with the original criteria, which chose \texttt{high} on every Sonnet turn. A prefetch experiment that alone measured $0$ to $+32\%$ (Section~\ref{sec:negative}) was also on in those runs. With both agents at \texttt{medium}, the difference was $-14\%$ to $+8\%$.

The recalibrated criteria run routine, well-specified turns at a lower level than open-ended ones.
Measured on puq code alone against the original criteria, in two cells of two or three sessions each, they cut cost by 19\% in long Sonnet sessions, despite one rewrite at the review turn, and by 13\% in short Opus sessions.

How often effort may change depends on where the request carries it. On Sonnet~5.5, puq code sent effort
as the request's top-level value, where each change rewrites the cached conversation. A session may therefore raise its effort but never lower it, and each raise
costs one rewrite. On Opus~5.5 it sent effort inside the messages, where the cache survives, so effort
is re-picked every turn.

\subsection{Model routing}
\label{sec:routing}

puq code's opt-in model router reuses the effort decision of Section~\ref{sec:effort}. A first turn rated
\texttt{medium} or lower runs the session on Claude Sonnet~5.5, and a higher rating runs it on Opus~5.5. A later turn rated \texttt{high} or above moves a Sonnet session to Opus, at most once. A session never steps back
down, because a model switch rewrites the cached conversation. The router can also match a request against user-defined kinds of work, such as exploring or documenting code, each
mapped to a model. It routes only on a confident pick, and the real-world
runs had such routes configured. These runs leave the protocol of Section~\ref{sec:method} on purpose:
the model differs between arms, and every agent runs at its default effort (Table~\ref{tab:routing}).

\paragraph{Hard scenario.} Every arm of this comparison is puq code (Table~\ref{tab:routing}). Routed, the ten-turn scenario cost \$0.65 per session against \$1.82 on
Opus~5.5 alone ($-64\%$), the same as on Sonnet~5.5 alone. The router rated both first turns
\texttt{medium} or lower and ran all twenty turns on Sonnet. The routed sessions made 30 calls against
47.5 on Opus, with less than half of Opus's cache reads, and each cost less than half as much as the
cheaper Opus session. Two sessions per arm give no usable interval. Haiku~4.5 alone cost \$1.31, twice
as much as Sonnet at half its prices. It needed about four times Sonnet's calls, read almost nine times
as many cached tokens, and failed one of its two sessions. This is why the lowest model the router picks by difficulty is Sonnet.

\paragraph{Real world.} On the real-world scenario, new to the agent, every
turn of all twelve sessions passed its tests, with no regressions. Claude Code ran on Opus~5.5 from a
clean profile, and puq code ran from one author's everyday profile. Against Claude Code, puq code on Opus~5.5 cost the same ($-1\%$, 95\% CI $-22\%$ to $+23\%$), in line with Section~\ref{sec:equal}. puq code with the router, which again kept every turn on Sonnet~5.5, cost 65\% less (95\% CI $-71\%$ to $-59\%$), or 71\% less at Sonnet's current cache-read price. It used fewer tokens of every kind: 46\% less output, 44\% fewer cache reads and 32\% fewer cache writes. It made 25 calls per session against 28, and its first request was 10.4--11.2k tokens against 17.7--17.8k.

\paragraph{Limits.} The router never escalated to Opus in these sessions, so the saving is Sonnet's
price on work Sonnet could do. Whether it escalates when a task needs Opus is untested here. Every cell
holds two to four sessions.

\section{RQ5: Comparison with Other Agents}
\label{sec:vendor}

RQ5 asks how the cost of puq code compares with that of other agents on the same models. Against each agent on the same model, puq code's cost per session differed as follows (a negative number means that puq code cost less):
\begin{itemize}
\item \emph{Claude Code from a clean profile, equal effort}: $-19\%$ to $-2\%$ at \texttt{high}, none of them resolved (Section~\ref{sec:equal}), and $-14\%$ to $+8\%$ at \texttt{medium} (Section~\ref{sec:effort}). A second short-session run on Opus~5.5, with six sessions per side, gave $-13\%$ (95\% CI $-23\%$ to $-2\%$,
Section~\ref{sec:others}).
\item \emph{Claude Code from a developer's everyday profile}, short sessions: $-51\%$ on Opus~5.5,
$-52\%$ on Sonnet~5.5 and $-15\%$ on Fable~5.1 (Section~\ref{sec:profile}).
\item \emph{Codex CLI, Muse Code and Antigravity}, each on its vendor's model, short sessions: $-28\%$
(95\% CI $-47\%$ to $+5\%$), $-71\%$ and $-30\%$, with six, two and one sessions per side
(Section~\ref{sec:others}).
\item \emph{OpenCode} on two open-weight models: $+18\%$ and $+34\%$, neither of them resolved, with fewer calls but more output (Section~\ref{sec:opencode}).
\item \emph{Claude Code on Opus~5.5, with puq code choosing its own model}: $-65\%$ on the real-world
scenario (95\% CI $-71\%$ to $-59\%$, Section~\ref{sec:routing}).
\end{itemize}

\begin{table*}[t]
\caption{Cost and tokens per session, puq code vs.\ Claude Code, both at \texttt{high} from clean profiles ($n=3$ per side; mean per
session; cost at the prices of Table~\ref{tab:prices}; $\Delta$ relative to Claude Code; 95\% Welch interval for the cost ratio, Section~\ref{sec:method}). Each entry gives puq code / Claude Code.}
\label{tab:tokens}
\small
\begin{tabular}{@{}lrrrrr@{}}
\toprule
Cell & Cost (USD) & Cost $\Delta$ [95\% CI] & Cache read & Cache write & Output \\
\midrule
Sonnet, 4 turns & 0.174 / 0.215 & $-19\%$ [$-38$, $+5$] & 265k / 356k ($-26\%$) & 17.0k / 21.7k ($-21\%$) & 7.8k / 9.0k ($-13\%$) \\
Opus, 4 turns & 0.479 / 0.487 & $-2\%$ [$-15$, $+14$] & 431k / 417k ($+4\%$) & 29.9k / 29.9k ($0\%$) & 12.2k / 12.7k ($-4\%$) \\
Sonnet, 12 turns & 1.59 / 1.80 & $-11\%$ [$-31$, $+13$] & 4.10M / 4.46M ($-8\%$) & 122k / 127k ($-3\%$) & 46.5k / 58.8k ($-21\%$) \\
Opus, 12 turns & 3.28 / 3.58 & $-8\%$ [$-27$, $+15$] & 6.75M / 6.95M ($-3\%$) & 156k / 151k ($+3\%$) & 57.5k / 71.7k ($-20\%$) \\
\bottomrule
\end{tabular}
\end{table*}

\begin{table*}[t]
\caption{Cost and tokens per session, four-turn scenario, puq code vs.\ Claude Code with a developer's
everyday profile (effort \texttt{high}, $n = 2$ per side; mean per session; cost at the prices of
Table~\ref{tab:prices}; $\Delta$ relative to Claude Code). Each entry gives puq code / Claude Code.}
\label{tab:profile}
\small
\begin{tabular}{@{}lrrrrrrr@{}}
\toprule
Model & Cost (USD) & First request & Cache read & Cache write & Fresh input & Output & Calls \\
\midrule
Opus 5.5 & 0.494 / 1.015 ($\mathbf{-51\%}$) & 9.8k / 34.7k & 453k / 950k ($-52\%$) & 38.5k / 59.2k ($-35\%$) & $<$0.1k / 49.0k & 10.5k / 16.7k ($-37\%$) & 20.0 / 17.0 \\
Sonnet 5.5 & 0.194 / 0.400 ($\mathbf{-52\%}$) & 9.8k / 37.1k & 350k / 886k ($-60\%$) & 21.0k / 48.4k ($-57\%$) & $<$0.1k / $<$0.1k & 7.1k / 10.2k ($-30\%$) & 19.5 / 17.5 \\
Fable 5.1 & 1.362 / 1.610 ($\mathbf{-15\%}$) & 9.7k / 36.6k & 482k / 899k ($-46\%$) & 65.8k / 57.7k ($+14\%$) & $<$0.1k / 0.4k & 8.4k / 13.2k ($-37\%$) & 22.5 / 17.0 \\
\bottomrule
\end{tabular}
\end{table*}

\subsection{Claude Code at equal settings}
\label{sec:equal}
puq code and Claude Code ran from clean profiles at \texttt{high} effort on the same models, three sessions
per cell. The same tests passed on both sides, with no regressions, and every session passed the cache
check. No cost difference in Table~\ref{tab:tokens} is resolved: every 95\% interval spans zero. The
consistent difference is output: on long sessions puq code produced about a fifth less output and
thinking ($-21\%$, 95\% CI $-36\%$ to $-3\%$, on Sonnet; $-20\%$, $-39\%$ to $+4\%$, on Opus). Of the sixteen differences in the table, only the first of these excludes zero. Cache traffic was within 8\%
everywhere except short Sonnet sessions. With \texttt{medium} on both sides, puq code used fewer tokens
on long Opus sessions (11\% fewer cache reads, 22\% less output) and somewhat more on the short ones.
Claude Code is a mature harness: two of the habits in Table~\ref{tab:journey}, batching and short test
output, were adopted from it.

\subsection{Claude Code with a developer's everyday profile}
\label{sec:profile}

Many developers run Claude Code with plugins, skills and MCP servers installed. Against Claude Code on one
author's everyday profile (11 plugins, 70 skills, 19 agents, 4 MCP servers), puq code with its defaults cost 51\% less
on Opus~5.5, 52\% less on Sonnet~5.5 and 15\% less on Claude Fable~5.1 (Table~\ref{tab:profile}). These runs used the four-turn scenario at \texttt{high} effort with $n = 2$ per side, and the same tests passed on both sides.

Claude Code's first request carried 35--37k tokens against puq code's 9.7--9.8k, and that prefix was re-read on every
call. Cache reads and writes make up about 85\% of the cost gap on Sonnet and about 39\% on Opus. On Opus
a similar share, 38\%, comes from 49k fresh input tokens that Claude Code sent on turn~1 of both
sessions, in requests outside its main loop. Without them the Opus gap would be $-40\%$. Output accounts
for the rest. On Fable~5.1, puq code read 46\% fewer cached tokens and produced 37\% less output, but its
14\% more cache writes, at \$12.50 per million, cancelled the saving on reads. For a developer whose
sessions are short and whose agent carries a heavy profile, the fixed prefix is a large part of the
bill. In long sessions, carried context dilutes the prefix within a few turns, and the clean-profile comparison of Section~\ref{sec:equal} is the better
guide.

\subsection{Other model families and vendor CLIs}
\label{sec:others}

The runs in this section used the four-turn scenario at \texttt{medium} effort on both sides, with each vendor's CLI on its own model. puq code cost 28\% less than Codex CLI (95\% CI $-47\%$ to $+5\%$), 71\% less than Muse Code and
30\% less than Antigravity (Table~\ref{tab:vendors}). Against Claude Code in the same runs it used
somewhat fewer tokens of each type and cost 13\% less (95\% CI $-23\%$ to $-2\%$). The same tests passed
on both sides in every session. Against the other three CLIs the gap in tokens is larger, and most of it
is cache reads, that is, context carried from call to call. puq code's first request was 6.0--6.7k
tokens on these providers, against 15.6k for Codex CLI, 28.4k for Muse Code and 12.0k for Antigravity. puq code also made fewer calls on all three. Token counts compare within a row only: tokenizers differ by
provider, and on Claude puq code's first request held 10.1k tokens.

\begin{table*}[t]
\caption{Cost and tokens per session in the four-turn scenario, a development build of puq code vs.\ each
vendor's own CLI on the same model (effort \texttt{medium} on both sides; mean per session; cost at the
prices of Table~\ref{tab:prices}; $\Delta$ relative to the vendor CLI). Each entry gives puq code / vendor CLI. Only Claude reports cache writes:
23.4k / 25.6k ($-9\%$).}
\label{tab:vendors}
\small
\begin{tabular}{@{}llrrrrrr@{}}
\toprule
Model & Vendor CLI & $n$ & Cost (USD) & Fresh input & Cache read & Output & Calls \\
\midrule
Claude Opus 5.5 & Claude Code & 6 / 6 & 0.331 / 0.381 ($-13\%$) & $<$0.1k / $<$0.1k & 279k / 311k ($-10\%$) & 7.9k / 9.5k ($-17\%$) & 13.8 / 12.3 \\
GPT-6 Sol & Codex CLI & 6 / 6 & 0.339 / 0.468 ($-28\%$) & 55.0k / 60.4k ($-9\%$) & 763k / 1,299k ($-41\%$) & 7.7k / 8.7k ($-11\%$) & 31.5 / 40.3 \\
Muse Spark 1.3 & Muse Code & 2 / 2 & 0.203 / 0.705 ($-71\%$) & 63.4k / 287k ($-78\%$) & 566k / 1,818k ($-69\%$) & 9.2k / 17.1k ($-46\%$) & 33.5 / 50.5 \\
Gemini 3.8 Flash & Antigravity & 1 / 1 & 0.381 / 0.546 ($-30\%$) & 227k / 251k ($-10\%$) & 1,565k / 3,029k ($-48\%$) & 24.9k / 34.7k ($-28\%$) & 51 / 67 \\
\bottomrule
\end{tabular}
\end{table*}

\begin{table*}[t]
\caption{Cost and tokens per session in the four-turn scenario, puq code (from source) vs.\
OpenCode~1.19.3 on the same open-weight model ($n = 3$ per side, effort \texttt{medium} for
MiMo-V2.6-Pro and \texttt{high} for DeepSeek V4 Pro; mean per session; cost at the prices of
Table~\ref{tab:prices}; $\Delta$ relative to OpenCode). Each entry gives puq code / OpenCode. Neither side reports cache writes.}
\label{tab:opencode}
\small
\begin{tabular}{@{}lrrrrrr@{}}
\toprule
Model & Cost (USD) & First request & Fresh input & Cache read & Output & Calls \\
\midrule
MiMo-V2.6-Pro & 0.0358 / 0.0304 ($+18\%$) & 6.3k / 7.9k ($-20\%$) & 33.2k / 29.1k ($+14\%$) & 410k / 540k ($-24\%$) & 22.7k / 18.1k ($+25\%$) & 21.0 / 27.0 \\
DeepSeek V4 Pro & 0.0423 / 0.0316 ($+34\%$) & 6.6k / 8.1k ($-18\%$) & 23.0k / 16.1k ($+42\%$) & 330k / 404k ($-18\%$) & 10.0k / 6.1k ($+64\%$) & 21.7 / 24.7 \\
\bottomrule
\end{tabular}
\end{table*}

Before one change, puq code read 12\% more cached tokens than Codex CLI (four pairs). After we stopped it from re-reading in full a skill it had already read, it read the 41\% fewer of Table~\ref{tab:vendors}.

These results come with four caveats. First, samples are small: $n = 6$ for Codex CLI, 2 for Muse Code and 1 for Antigravity. Second, only the four-turn scenario was run here, where a lean prefix matters most. Third, the cache-integrity check of Section~\ref{sec:method} is defined for Anthropic's explicit cache breakpoints and does not apply to these providers, whose caching is automatic. Fourth, pilot sessions that ran before the skill change, on other builds or with the build not recorded are excluded. Counting them, the GPT-6 Sol gap in cache reads was $-17\%$ ($n = 12$ per side; Codex CLI passed 11 of 12) and the Muse Spark gap $-70\%$ ($n = 5$; 4 of 5 passed on each side). The Antigravity pilots are left out entirely: one had a usage-parsing error, and another failed the tests on the Antigravity side.

\subsection{OpenCode on open-weight models}
\label{sec:opencode}

Against OpenCode~1.19.3, an open-source third-party agent, puq code cost 18\% more on MiMo-V2.6-Pro and
34\% more on DeepSeek V4 Pro (Table~\ref{tab:opencode}). Neither difference is resolved with three sessions per side (95\% CI $-70\%$ to $+487\%$ and $-35\%$ to $+159\%$). Both agents ran the four-turn scenario on models
served through OpenCode Go, on the same key, with effort \texttt{medium} for MiMo-V2.6-Pro and
\texttt{high} for DeepSeek V4 Pro. All twelve sessions are reported, and every
session passed the same tests. A first run on six models at default effort is discarded: a bug in our
benchmark runner started OpenCode outside its working copy. For four of those models OpenCode offers no
effort setting that matches puq code's, so the reported run covers the other two.

puq code's first request was about a fifth smaller, and it made fewer calls on both models. However, it produced more output: 25\% more on MiMo-V2.6-Pro, in two of three pairs, and 64\% more on DeepSeek V4
Pro, in all three. Cache reads were mixed. The MiMo-V2.6-Pro mean rests on one OpenCode session of 38
calls and 939k cached tokens. By median, puq code read 8\% more. On DeepSeek V4 Pro puq code read fewer
cached tokens in two of three pairs. All of its extra fresh input there comes from a single request:
22.3k tokens that the provider served uncached, although the calls before and after it read the same
prefix from cache. Without that request, puq code's fresh input is 4\% below OpenCode's. The cache check
of Section~\ref{sec:method} does not apply to these providers' automatic caching.

\section{Negative Results and Measurement Lessons}
\label{sec:negative}

These levers measured worse on the session benchmark, or within noise, and are turned off.

\emph{Prefetching likely code at the start of a turn.} Prefetching the three likeliest files whole
raised cost by 32\% on short Sonnet sessions, 9\% on short Opus and 5\% on long Sonnet, and was flat on
long Opus. Calls did not drop, and the prefetched files only added cache writes. Prefetching only the
located lines for a ``where is'' question cut single-turn find tasks by 38--44\%, but on the shipped
build it stayed within noise ($+1\%$ in the eight-turn scenario, $-4\%$ in the long one).

\emph{Reshaping grep results.} Less surrounding context was kept, and the best match was widened to
its enclosing declaration. Grep output fell from 61.5k to 44.4k characters across 23 reshaped greps, but
long Sonnet sessions made 57--60 calls instead of 47--52 and cost 17\% more.

\emph{Stepping simple prompts down to a cheaper model.} With Sonnet~5 as the main model, a cascade
sent prompts that the decision model rated as small work to Haiku~4.5 and stepped back up once if its
end-of-turn verdict was weak. On eleven single-turn tasks the cost fell by 30\%, with an interval
spanning zero, while calls rose by 3.3 per task, with an interval excluding zero. On edit tasks Haiku
took far more turns.

\emph{Handing discovery to a sub-agent.} The decision model granted the sub-agent tool on the first
turn of long sessions, but the main model never delegated in six sessions. The only effect was 1.5k more
tokens of prefix.

\emph{Re-picking effort every turn through the request's top-level value} (Sonnet~5.5). Each change
rewrote 50--109k tokens of history, which is the reason for the ``raise, never lower'' rule of Section~\ref{sec:effort}.

These results have one thing in common: a change that saves tokens \emph{per call} can add \emph{calls} or \emph{writes}, and in a
long session those cost more. This matches an independent finding that tool-output token reduction and
billed-cost reduction correlate at only $r = 0.15$~\cite{weinberger2026token}.

\paragraph{Measuring the product.} Three of our own measurements would have overstated the results, and each was caught by measuring again.

\emph{A configuration that never shipped.} A single-turn puq optimizer arm with a default feature
switched off, and with the long-output filter switched on by task type, which the product cannot know,
measured $-55\%$. The shipped default measured $-40\%$.

\emph{Small repositories hide scope bugs.} The search and the repository map considered the first
400 files of the version-control listing, so in a 6,448-file repository of our own they never reached
most of the code. No benchmark repository had more than 80 files, so none could show it.

\emph{Single-turn gains do not transfer.} The puq optimizer's 40--61\% in single-turn tasks fell to
within noise in multi-turn sessions (Section~\ref{sec:decide-search}), and prefetching the located lines
cut single-turn find tasks by 38--44\% but left session cost within noise.

Optimizations are necessary: on their own, they halved an Opus session. But whether a rule or a decision saves anything can only be established by measuring the shipped build on whole sessions.

\needspace{6\baselineskip}
\section{Threats to Validity}

\paragraph{Construct.}
Costs are token counts priced with one list-price table, not invoices.
What a user pays depends on the channel through which the tokens are bought. Reported cache writes, all on Claude, are priced at the five-minute rate, whatever cache lifetime
an agent requested. Apart from one Haiku~4.5 session in Table~\ref{tab:routing}, every session in the tables passed every
test, so the benchmark does not separate the agents on
quality. ``The same result'' means that the same tests passed. Less output may also mean, for example, a
shorter review, and what a test-graded task measures depends on what its tests
require~\cite{ding2026specoracle}. OpenCode's applied effort is inferred from its source code. Its session records name only the
requested setting.

\needspace{4\baselineskip}
\paragraph{External.}
The study covers three repositories and two languages. The long scenario was run only on Anthropic
models. The other providers were run only in the four-turn scenario, with small samples. Cache rules differ by provider. D1 and the effort--cache interaction follow Anthropic's documented
rules for top-level and per-message effort and need not carry over to other providers. The decision model is one model, served by puq.ai. A decision model with other calibration, or a
main model that makes these decisions well itself, would change the balance of Section~\ref{sec:decisions}.

\needspace{4\baselineskip}
\paragraph{Fairness.}
Every same-model comparison fixes effort by flag, except the default-settings one of
Section~\ref{sec:effort}. That one and Section~\ref{sec:routing} compare the agents at their defaults, where
each agent's effort policy, which changes between releases, is part of the result. We develop one of the compared agents (see the disclosure in Section~\ref{sec:future}).

\section{Related Work}

\paragraph{The harness and accuracy.} SWE-agent showed that interface design changes agent
performance~\cite{yang2024sweagent}, and Agentless that a simple pipeline can be competitive at low
cost~\cite{xia2025agentless}. Terminal-Bench reports spreads across harnesses for the same
model, though it finds that the choice of model usually matters more~\cite{merrill2026terminalbench}.

\paragraph{The harness and cost.} Changing only the harness, which the authors call the orchestration layer, cut cost per task by 41\% across
six models at about equal quality~\cite{sayedali2026harness}. Vats and Golev find that harness choice
changes tokens per solved task by up to 40$\times$, while pass rates differ by 0--8
points~\cite{vats2026scaffold}. SoL-Pi searches harness designs automatically and reports 44.7--49.0\%
less token traffic and about one third lower API cost at performance comparable to Pi, with estimated
hourly savings against native Codex and Claude Code harnesses~\cite{liu2026solpi}. It extends
Pi~\cite{pi2026} and reaches its savings by automated
search where we report measured manual changes. ParetoSaddler likewise searches for harnesses that are
better in both quality and cost~\cite{qian2026paretosaddler}. Trajectory
reduction~\cite{xiao2026agentdiet}, observation masking~\cite{lindenbauer2025complexity} and cache-aware
prompt layout~\cite{lumer2026cache} each address part of the same budget. Yu et al.\ measure the prefill, that is, the processing of prompt tokens, that
a caching runtime actually executes and find that a shorter prompt can cost more if it rewrites cached
history. In one of their configurations prompt volume fell by a third while uncached prefill grew
sevenfold~\cite{yu2026physical}, the trade-off behind our negative results
(Section~\ref{sec:negative}). Against all this, a neutral harness cost 1.2--1.6 times as much per solved
task as vendor-native harnesses by observed-usage estimates, though billed spend left the ordering for
the Anthropic model unresolved~\cite{arjmandi2026harness}. Token reduction also need not reduce cost~\cite{weinberger2026token}. Cost-aware evaluation is argued for
in~\cite{kapoor2024agents,kapoor2025hal}.

\paragraph{Routing, cascades and compression.} Choosing the model per request has been studied outside
agents. RouteLLM learns from preference data when a query can go to a weaker model, cutting cost by more
than half in some settings without losing quality~\cite{ong2024routellm}. FrugalGPT cascades a query from
cheaper to more expensive models until a scorer accepts the answer, matching the best single model at up to 98\% lower
cost~\cite{chen2023frugalgpt}. In an agent session the choice interacts with the cache: a model switch
rewrites the cached conversation, so puq code decides once per session and moves up at most once. Our per-prompt cascade added calls. LLMLingua compresses prompts by up to
20$\times$ with a small language model~\cite{jiang2023llmlingua}. Our digests and filters compress tool
output before it enters the context, mostly by rule, and leave the cached prefix untouched.

\paragraph{Prompt caching in agents.} Closest to RQ2, Zhang et al.\ study 120 prompt-caching pull
requests in ten open-source agent systems and find that most mis-integrations fail silently. They detect them with CACHELINT, which locates caching call sites with CodeQL and checks each one's preconditions,
some through an LLM~\cite{zhang2026silent}. Our defect classes are the runtime
view of the same problem in one agent, with measured costs. Practitioner guidance from Manus already
advised a stable prompt prefix, an append-only context, and no tools added or removed
mid-task~\cite{ji2025manus}, the rule D2 broke. Anthropic's API offers cache diagnostics that report
where consecutive requests diverged~\cite{anthropic2026caching}. Our rule needs only the usage numbers.
Anthropic also sets Opus~5.5's default effort to \texttt{medium}~\cite{anthropic2026effort}, so our effort result agrees in direction with Anthropic's own default, and what we add is its measured size.

\paragraph{Methodology.} We report multiple runs for most cells and 95\% intervals for the main
differences, as recommended~\cite{bjarnason2026randomness,miller2024errorbars}. We also validated every added test both ways, matching the oracle-solver and trivial-agent items of the
Agentic Benchmark Checklist~\cite{zhu2025abc}.

\paragraph{Positioning.} Earlier work has shown that harnesses matter and that routing between models saves cost. Our contribution is
the inside view of the cost work on our own production agent: a map of levers with measured effects, a
defect taxonomy with a retroactively tested diagnostic, a design for decision models in an agent loop
with what each decision saved, and negative results.

\section{Conclusion and Future Work}
\label{sec:future}

Most of what a coding agent is billed for is chosen by its harness, and a harness can change it in two
ways. Optimizations, fixed rules, change what the model is made to re-read and how many calls it takes. With the model, effort, task prompts and tests fixed, they cut the cost of a twelve-turn session by 51\%
on Opus~5.5 and 28\% on Sonnet~5.5. Decisions, made by a small decision model, choose what enters the
context and what the session runs on, and the session-level ones saved the most. The effort level changed cost by 17--40\%. With its model router choosing Sonnet~5.5, puq code finished a new real-world benchmark for 65\% less than Claude
Code on Opus~5.5, with every test passing. All decisions together cost under 0.1\% of a session, and
search ranked by the decision model finds code that word overlap cannot.

Without measurement, both kinds of lever also raised cost. Effort criteria that chose \texttt{high} on every
Sonnet turn made puq code 10--54\% more expensive than Claude Code at default settings. Summarizing mid-sized
file reads drew a re-read of each file. Several decisions that cut tokens per call raised cost. Gains
measured on single-turn tasks fell to within noise in sessions. We would carry four practices to another harness. Keep the prefix byte-stable and decide once what it depends on. Count calls and carried context, not
tokens per call. Give every decision a threshold set by the cost of an error and a path without the
model. Measure the shipped build on whole sessions.

Against other agents on the same models, puq code cost about the same as or slightly less than Claude Code at equal settings. It cost
less than Claude Code with a developer's everyday profile and less than three vendor CLIs in short
sessions. Against OpenCode on two open-weight models it made fewer calls but produced more output and
cost more, a difference that is not resolved (Section~\ref{sec:vendor}).

All numbers here are in-sample. The real-world benchmark was new to the agent, but we built it. Next, we
will evaluate the frozen harness on a held-out scenario that it never saw during development: a
third-party repository whose turns replay that project's own upstream pull requests, graded by the
project's own tests. We will also test the router on work that needs Opus~5.5, where it must escalate,
and ablate each decision in sessions on stronger and weaker main models. We will replay before/after builds on the
same day and rerun the comparisons with other agents from one tagged release. We will extend those comparisons to the long
scenario and to larger samples, starting with the output gap against OpenCode. We also expect the savings from decisions to grow as the decision model's criteria are specialized for each programming language, which we have not yet measured.

\paragraph{Disclosure.} We develop puq code, one of the compared agents, at puq.ai~\cite{puq2026code}, and puq.ai sells access
to models, including those studied here, through its gateway. We built the agent, the benchmark and the
analysis. We used an AI assistant (Claude, Anthropic) in preparing this paper, and
we take full responsibility for the content. All measurements were produced by the session benchmark.

\bibliographystyle{ACM-Reference-Format}
\bibliography{refs}

@inproceedings{yang2024sweagent,
  title     = {{SWE-agent}: Agent-Computer Interfaces Enable Automated Software Engineering},
  author    = {Yang, John and Jimenez, Carlos E. and Wettig, Alexander and Lieret, Kilian and Yao, Shunyu and Narasimhan, Karthik and Press, Ofir},
  booktitle = {Advances in Neural Information Processing Systems (NeurIPS)},
  year      = {2024},
  note      = {arXiv:2405.15793}
}

@article{xia2025agentless,
  title   = {Demystifying {LLM}-Based Software Engineering Agents},
  author  = {Xia, Chunqiu Steven and Deng, Yinlin and Dunn, Soren and Zhang, Lingming},
  journal = {Proceedings of the ACM on Software Engineering},
  volume  = {2},
  number  = {FSE},
  year    = {2025},
  note    = {arXiv:2407.01489 (as Agentless)}
}

@article{kapoor2024agents,
  title   = {{AI} Agents That Matter},
  author  = {Kapoor, Sayash and Stroebl, Benedikt and Siegel, Zachary S. and Nadgir, Nitya and Narayanan, Arvind},
  journal = {arXiv preprint arXiv:2407.01502},
  year    = {2024}
}

@article{kapoor2025hal,
  title   = {Holistic Agent Leaderboard: The Missing Infrastructure for {AI} Agent Evaluation},
  author  = {Kapoor, Sayash and Stroebl, Benedikt and Kirgis, Peter and Nadgir, Nitya and Siegel, Zachary S. and Wei, Boyi and Xue, Tianci and Chen, Ziru and Chen, Felix and Utpala, Saiteja and Ndzomga, Franck and Oruganty, Dheeraj and Luskin, Sophie and Liu, Kangheng and Yu, Botao and Arora, Amit and Hahm, Dongyoon and Trivedi, Harsh and Sun, Huan and Lee, Juyong and Jin, Tengjun and Mai, Yifan and Zhou, Yifei and Zhu, Yuxuan and Bommasani, Rishi and Kang, Daniel and Song, Dawn and Henderson, Peter and Su, Yu and Liang, Percy and Narayanan, Arvind},
  journal = {arXiv preprint arXiv:2510.11977},
  year    = {2025}
}

@article{merrill2026terminalbench,
  title   = {{Terminal-Bench}: Benchmarking Agents on Hard, Realistic Tasks in Command Line Interfaces},
  author  = {Merrill, Mike A. and Shaw, Alexander G. and Carlini, Nicholas and Li, Boxuan and Raj, Harsh and others},
  journal = {arXiv preprint arXiv:2601.11868},
  year    = {2026}
}

@article{vats2026scaffold,
  title   = {The Scaffold Effect in Coding Agents: Harness Choice as a Hidden Variable in Coding-Agent Evaluation},
  author  = {Vats, Naman and Golev, Oleg},
  journal = {arXiv preprint arXiv:2607.22585},
  year    = {2026}
}

@article{sayedali2026harness,
  title   = {The Harness Effect: How Orchestration Design Sets the Token Economics of Enterprise Agentic {AI}},
  author  = {{Sayed Ali}, Muayad and Novik, Aliaksandra and Boddupally, Anji and Yavorskyi, Artem and Nickerson, Chris and Rica, Daniel and DuGranrut, Emily and Leung, Felix and Prince, Garrett and Barnett, Grace and Robinson, Heath and {Al Ahmad}, Hosain and Resnick, Jesse and Meruga, Jyothi Swaroop and Kuznetsov, Leonid and Gorham, Luke and Schmoll, Marie and Paciullo, Michael and Das, Saumya and Sheripally, Sharath and Griscom, Tommy and Osadchyi, Mykyta and Mantri, Neha and Westrum, Nick and Benowitz, Olivia and Kulkarni, Parikshith and Chernyshov, Radik and Vasudev, Rakshith and Nadimpally, Rohith and Gangadevi, Vikas and AlShikh, Waseem},
  journal = {arXiv preprint arXiv:2607.06906},
  year    = {2026}
}

@article{liu2026solpi,
  title   = {{SoL-Pi}: Recursively Scaling Auto-Research Loops for Efficient Agent Harness},
  author  = {Liu, Haozhe and Ye, Tian and Gao, Sensen and Cao, Qihang and Li, Yitong and Zhuge, Mingchen and Wang, Duomin and Zhang, Ruihua and Luo, Ping and Bian, Jiawang and Zhu, Lei and Zhu, Ligeng and Xie, Enze and Han, Song},
  journal = {arXiv preprint arXiv:2609.20519},
  year    = {2026}
}

@article{arjmandi2026harness,
  title   = {Harness or Model? Isolating the Harness Effect in Agentic Coding with a Contamination-Controlled Private Suite},
  author  = {Arjmandi, Mohsen},
  journal = {arXiv preprint arXiv:2609.11987},
  year    = {2026}
}

@article{weinberger2026token,
  title   = {Token Reduction Is Not Cost Reduction},
  author  = {Weinberger, Sarel and Hozez, Amir},
  journal = {arXiv preprint arXiv:2607.12161},
  year    = {2026}
}

@article{xiao2026agentdiet,
  title   = {Reducing Cost of {LLM} Agents with Trajectory Reduction},
  author  = {Xiao, Yuan-An and Gao, Pengfei and Peng, Chao and Xiong, Yingfei},
  journal = {Proceedings of the ACM on Software Engineering},
  volume  = {3},
  number  = {FSE},
  year    = {2026},
  note    = {arXiv:2509.23586}
}

@inproceedings{lindenbauer2025complexity,
  title     = {The Complexity Trap: Simple Observation Masking Is as Efficient as {LLM} Summarization for Agent Context Management},
  author    = {Lindenbauer, Tobias and Slinko, Igor and Felder, Ludwig and Bogomolov, Egor and Zharov, Yaroslav},
  booktitle = {4th Deep Learning for Code Workshop (DL4C) at NeurIPS},
  year      = {2025},
  note      = {arXiv:2508.21433}
}

@article{lumer2026cache,
  title   = {Don't Break the Cache: An Evaluation of Prompt Caching for Long-Horizon Agentic Tasks},
  author  = {Lumer, Elias and Nizar, Faheem and Jangiti, Akshaya and Frank, Kevin and Gulati, Anmol and Phadate, Mandar and Subbiah, Vamse Kumar},
  journal = {arXiv preprint arXiv:2601.06007},
  year    = {2026}
}

@article{bjarnason2026randomness,
  title   = {On Randomness in Agentic Evals},
  author  = {Bjarnason, Bjarni Haukur and Silva, Andr{\'e} and Monperrus, Martin},
  journal = {arXiv preprint arXiv:2602.07150},
  year    = {2026}
}

@article{zhu2025abc,
  title   = {Establishing Best Practices for Building Rigorous Agentic Benchmarks},
  author  = {Zhu, Yuxuan and Jin, Tengjun and Pruksachatkun, Yada and Zhang, Andy and Liu, Shu and Cui, Sasha and Kapoor, Sayash and Longpre, Shayne and Meng, Kevin and Weiss, Rebecca and Barez, Fazl and Gupta, Rahul and Dhamala, Jwala and Merizian, Jacob and Giulianelli, Mario and Coppock, Harry and Ududec, Cozmin and Sekhon, Jasjeet and Steinhardt, Jacob and Kellermann, Antony and Schwettmann, Sarah and Zaharia, Matei and Stoica, Ion and Liang, Percy and Kang, Daniel},
  journal = {arXiv preprint arXiv:2507.02825},
  year    = {2025}
}

@article{miller2024errorbars,
  title   = {Adding Error Bars to Evals: A Statistical Approach to Language Model Evaluations},
  author  = {Miller, Evan},
  journal = {arXiv preprint arXiv:2411.00640},
  year    = {2024}
}

@misc{omp2026,
  author       = {B{\"o}l{\"u}k, Can and {Stencil Labs}},
  title        = {oh-my-pi ({OMP}): A Coding Agent with the {IDE} Wired In},
  year         = {2026},
  howpublished = {\url{https://github.com/can1357/oh-my-pi}},
  note         = {MIT License}
}

@misc{pi2026,
  author       = {Zechner, Mario and {Earendil Works}},
  title        = {Pi: {AI} Agent Toolkit},
  year         = {2026},
  howpublished = {\url{https://github.com/earendil-works/pi}},
  note         = {Formerly pi-mono. MIT License}
}

@misc{anthropic2026pricing,
  author       = {{Anthropic}},
  title        = {Pricing},
  year         = {2026},
  howpublished = {\url{https://platform.claude.com/docs/en/about-claude/pricing}},
  note         = {Claude Developer Platform documentation, accessed October 19, 2026}
}

@misc{anthropic2026caching,
  author       = {{Anthropic}},
  title        = {Prompt Caching},
  year         = {2026},
  howpublished = {\url{https://platform.claude.com/docs/en/build-with-claude/prompt-caching}},
  note         = {Claude Developer Platform documentation, accessed November 4, 2026}
}

@misc{anthropic2026notes,
  author       = {{Anthropic}},
  title        = {Claude Developer Platform Release Notes, October 7, 2026},
  year         = {2026},
  howpublished = {\url{https://platform.claude.com/docs/en/release-notes/overview}},
  note         = {Sonnet 5.5 cache reads lowered from \$0.20 to \$0.10 per million tokens}
}

@misc{anthropic2026effort,
  author       = {{Anthropic}},
  title        = {Effort},
  year         = {2026},
  howpublished = {\url{https://platform.claude.com/docs/en/build-with-claude/effort}},
  note         = {Claude Developer Platform documentation, accessed November 4, 2026}
}

@misc{anthropic2026thinking,
  author       = {{Anthropic}},
  title        = {Thinking},
  year         = {2026},
  howpublished = {\url{https://platform.claude.com/docs/en/build-with-claude/thinking}},
  note         = {Claude Developer Platform documentation, accessed November 9, 2026}
}

@misc{openai2026pricing,
  author       = {{OpenAI}},
  title        = {Pricing},
  year         = {2026},
  howpublished = {\url{https://developers.openai.com/api/docs/pricing}},
  note         = {Accessed November 5, 2026}
}

@misc{google2026pricing,
  author       = {{Google}},
  title        = {Gemini Developer {API} Pricing},
  year         = {2026},
  howpublished = {\url{https://ai.google.dev/gemini-api/docs/pricing}},
  note         = {Accessed November 5, 2026}
}

@misc{meta2026pricing,
  author       = {{Meta}},
  title        = {Pricing and Rate Limits},
  year         = {2026},
  howpublished = {\url{https://dev.meta.ai/docs/pricing-rate-limits}},
  note         = {Accessed November 5, 2026}
}

@misc{xiaomi2026pricing,
  author       = {{Xiaomi}},
  title        = {{MiMo} {API} Model List},
  year         = {2026},
  howpublished = {\url{https://platform.xiaomimimo.com/api/v1/models}},
  note         = {Per-token prices, accessed November 5, 2026}
}

@misc{deepseek2026pricing,
  author       = {{DeepSeek}},
  title        = {Models \& Pricing},
  year         = {2026},
  howpublished = {\url{https://api-docs.deepseek.com/quick_start/pricing}},
  note         = {Accessed November 5, 2026}
}

@article{zhang2026silent,
  title   = {Silent and Costly: Characterizing and Detecting Prompt-Caching Mis-Integration in {LLM} Agents},
  author  = {Zhang, Ying and Guo, Ruoqi and Liu, Yi and Deng, Gelei and Li, Yuekang and Liu, Yepang and Zhang, Leo},
  journal = {arXiv preprint arXiv:2610.34817},
  year    = {2026},
  note    = {Accepted at ICSE 2027}
}

@article{yu2026physical,
  title   = {The Physical Cost of Context: Quality-Constrained Resource Accounting for Coding Agents},
  author  = {Yu, Zhongming and Ma, Yitong and Yu, Hengjia and Yuan, Boqin and Lin, Xiangye and Zhang, Hejia and Zhao, Jishen},
  journal = {arXiv preprint arXiv:2610.34763},
  year    = {2026},
  note    = {Accepted at the NeurIPS 2026 Workshop on Resource-Aware Agentic AI (RAAAI)}
}

@article{qian2026paretosaddler,
  title   = {{ParetoSaddler}: Pareto-Guided Optimization of Agent Harnesses for Quality and Cost},
  author  = {Qian, Xingzhi and Park, Sungho and Tan, Rongyuan and Yu, Jianbo and Zhang, Jue and Cavallaro, Lorenzo and Xia, Menglin and Chen, Yanzhi and Xu, Xinnuo and Kang, Yu and Zheng, Xinran and Somashekar, Gagan and Zhang, Xuchao and Bansal, Chetan and Lin, Qingwei and R{\"u}hle, Victor},
  journal = {arXiv preprint arXiv:2611.02079},
  year    = {2026}
}

@article{ding2026specoracle,
  title   = {What the Specification Did Not Say: Specification-Oracle Gaps in Test-Graded Coding-Agent Benchmarks},
  author  = {Ding, Fei},
  journal = {arXiv preprint arXiv:2610.30635},
  year    = {2026}
}

@misc{ji2025manus,
  author       = {Ji, Yichao},
  title        = {Context Engineering for {AI} Agents: Lessons from Building {Manus}},
  year         = {2025},
  howpublished = {\url{https://manus.im/blog/Context-Engineering-for-AI-Agents-Lessons-from-Building-Manus}},
  note         = {Manus blog, July 18, 2025}
}

@article{ong2024routellm,
  title   = {{RouteLLM}: Learning to Route {LLMs} with Preference Data},
  author  = {Ong, Isaac and Almahairi, Amjad and Wu, Vincent and Chiang, Wei-Lin and Wu, Tianhao and Gonzalez, Joseph E. and Kadous, M. Waleed and Stoica, Ion},
  journal = {arXiv preprint arXiv:2406.18665},
  year    = {2024}
}

@article{chen2023frugalgpt,
  title   = {{FrugalGPT}: How to Use Large Language Models While Reducing Cost and Improving Performance},
  author  = {Chen, Lingjiao and Zaharia, Matei and Zou, James},
  journal = {arXiv preprint arXiv:2305.05176},
  year    = {2023}
}

@article{jiang2023llmlingua,
  title   = {{LLMLingua}: Compressing Prompts for Accelerated Inference of Large Language Models},
  author  = {Jiang, Huiqiang and Wu, Qianhui and Lin, Chin-Yew and Yang, Yuqing and Qiu, Lili},
  journal = {arXiv preprint arXiv:2310.05736},
  year    = {2023}
}

@misc{puq2026code,
  author       = {{puq.ai}},
  title        = {puq code: The Coding Agent for Your Terminal},
  year         = {2026},
  howpublished = {\url{https://puq.ai/code}},
  note         = {Accessed November 19, 2026}
}

\end{document}